\documentclass[11pt]{article}
\usepackage[T1]{fontenc}
\usepackage[utf8]{inputenc}
\usepackage{lmodern}
\usepackage[margin=1.25in]{geometry}
\usepackage{amsmath,amssymb,amsthm}
\usepackage{graphicx}
\usepackage{booktabs}
\usepackage{array}
\usepackage{microtype}
\usepackage[hidelinks]{hyperref}
\usepackage{url}

\newtheorem{proposition}{Proposition}

\title{GateCheck: Executable Semantic Contracts for Silent Failures in Learned Gates and Attention Components}
\author{Siddhant Agarwal\\Independent Researcher\\\texttt{siddhant4583agarwal@gmail.com}}
\date{}

\begin{document}
\maketitle

\begin{abstract}
Neural attention and gating code can train and preserve tensor shapes while silently ignoring a mask, option, branch, or gradient path. We present GateCheck, executable semantic contracts for component dynamics, forward effect, gradient connectivity, batch independence, protected-input invariance, and declared-option influence. GateBench-v2 contains 63 semantic-mutant configurations and 33 valid controls evaluated through 17,280 executions. The full suite detects every controlled mutant and flags no controls (exact 95\% intervals: recall 0.943--1.00; specificity 0.894--1.00), whereas runtime/shape checks detect 9.5\%. Matched PyTorch and JAX implementations yield identical decisions for five definitions. A public-patch pilot contributes five buggy/fixed micro-replay pairs: every buggy replay violates its prespecified contract and every fixed replay passes, although these reductions are not full historical environments and the exact interval is wide (0.478--1.00). Retrospective verification by two external engineers identifies nine unanimous inclusion candidates in a frozen 35-change pool; four remain unexecuted. A patient-grouped brain-tumor study proves that singleton softmax creates an identity gate with zero parameter gradient. Repairs restore mechanism but do not establish a clean Dice benefit on 35 held-out patients. GateCheck supports pre-training software-integrity checks; passing contracts does not establish model quality or universal defect detection.

\medskip\noindent\textbf{Keywords:} Deep-learning software $\cdot$ Semantic contracts $\cdot$ Metamorphic testing $\cdot$ Attention $\cdot$ Silent failures
\end{abstract}

\section{Introduction}
Neural networks are programs as well as statistical models. A module can train, preserve tensor shapes, and produce plausible predictions while silently ignoring the mechanism its name promises. Broadcasting and residual paths make such defects especially easy to conceal in learned gates and attention components.

Our motivating audit found global pooling and a one-output convolution followed by softmax on a $B\times1\times1\times1$ tensor. The attention map was identically one: the gate returned its input and the score parameters received zero gradient. Training curves or final Dice scores could not establish that this branch was active.

Empirical work documents diverse deep-learning faults~\cite{humbatova2020taxonomy}, including 77 reproduced silent Keras/TensorFlow bugs~\cite{tambon2023silent}. Defects4ML provides reproducible faults~\cite{morovati2023bugs}, but an audit found that only 18.5\% of 314 eligible benchmark faults met all realism conditions and 52\% of reproduction attempts succeeded~\cite{jahangirova2024real}. Public provenance and faithful execution therefore require separate evidence.

We introduce GateCheck, executable local contracts for neural-component integrity, and GateBench-v2, 63 controlled mutant configurations plus 33 valid controls. Four questions organize the evaluation: which contracts expose silent defects (RQ1), what is lost by runtime-only testing (RQ2), whether contracts transfer to public patches and another framework (RQ3), and what integrity establishes in an end-to-end case study (RQ4). Evidence includes 17,280 controlled executions, five patch-derived buggy/fixed micro-replays, PyTorch--JAX parity, retrospective verification of 35 public changes, and patient-grouped MRI analysis. Controlled detection is not universal bug detection; reduced replays are not complete historical reproductions; and a functional repair need not improve task accuracy.

\section{Background and Related Work}
Squeeze-and-Excitation, CBAM, and Attention U-Net impose different gating semantics~\cite{hu2018se,woo2018cbam,oktay2018attention}. We study $G_\theta(X)=X\odot A_\theta(X)$ for spatial $B\times C\times H\times W$ or sequence $B\times T\times D$ inputs, with documented broadcasting. Residual variants use $(1-\rho)X+\rho X\odot A_\theta(X)$ for declared $\rho>0$.

\begin{proposition}[Singleton-softmax collapse]
For $z\in\mathbb{R}^1$, $a=\mathrm{softmax}(z)=1$ and $\partial a/\partial z=0$. Consequently, $X\odot a=X$ and score-layer parameters receive zero gradient.
\end{proposition}
\begin{proof}
$a_1=e^{z_1}/e^{z_1}=1$. The softmax derivative $a_i(\delta_{ij}-a_j)$ is therefore $1(1-1)=0$; substitution and the chain rule establish the claim.
\end{proof}
This concerns a normalized axis of length one, not softmax attention generally.

DeepXplore, TensorFuzz, CRADLE, and NNSmith address behavioral, coverage, backend, or compiler faults~\cite{pei2017deepxplore,odena2019tensorfuzz,pham2019cradle,liu2023nnsmith}. PyTea addresses tensor shapes~\cite{jhoo2021pytea}; DEBAR and GRIST address numerical bugs~\cite{zhang2020debar,yan2021grist}. Shape correctness and backend agreement cannot exclude an identical no-op in both implementations. QuickCheck, MLCheck, and aNNoTest motivate executable properties and valid input generation~\cite{claessen2000quickcheck,sharma2021mlcheck,rezaalipour2023annotest}. DeepMutation and DeepCrime evaluate mutation adequacy~\cite{ma2018deepmutation,humbatova2021deepcrime}. GateCheck instead tests declared component-level relations before training; its benchmark measures controlled mechanism discrimination, not real-fault prevalence.

\section{Executable Contracts}
Let $D(U,V)=\|U-V\|_2/(\|V\|_2+10^{-12})$, let $X'$ be a distinct input, and let $\tilde X$ change only sample 1. Seven probes apply to multiplicative gates:
\begin{enumerate}
\item Runtime/shape: calls succeed, $G(X)$ matches the input shape, and attention obeys declared broadcasting and batch preservation.
\item Finiteness: attention and output contain neither NaN nor infinity.
\item Non-constancy: $\mathrm{std}(A(X))\ge\tau_c$.
\item Input response: $D(A(X'),A(X))\ge\tau_r$.
\item Forward effect: $D(G(X),X)\ge\tau_f$ when modulation is declared.
\item Gradient connectivity: for $L=\mathrm{mean}(G(X)^2)$, $\sum_{p\in\theta}\|\nabla_pL\|_1\ge\tau_g$ for a trainable gate.
\item Batch independence: changes to sample 1 preserve other samples:
\begin{equation}
q_b=\max\{D(G(\tilde X)_{2:B},G(X)_{2:B}),\,D(A(\tilde X)_{2:B},A(X)_{2:B})\}\le\tau_b.
\end{equation}
\end{enumerate}
Thresholds are $\tau_c=\tau_r=\tau_f=10^{-6}$, $\tau_g=10^{-10}$, and $\tau_b=10^{-5}$. Legitimate designs can opt out of inapplicable contracts: constant initialization, training-mode batch normalization, and a deliberately zero residual mixture are examples. A failing probe is meaningful only relative to the declared mechanism.

Two schemas cover attention interfaces. Option influence compares options $o\neq o'$ documented to change the computation and requires
\begin{equation}
D(F(X;o),F(X;o'))\ge\tau_r.
\end{equation}
For protected-input invariance, let $\hat X$ change only a region excluded by mask $M$. The requirement is $D(F(X,M),F(\hat X,M))\le\tau_b$. These schemas expose discarded scaling, conditioning, arguments, or masks; their applicability requires domain assertions rather than inferred intent.

Inputs and parameters are seeded. Spatial and sequence counterfactuals reverse their spatial/token axis and apply an affine transform; batch counterfactuals change only sample 1. Defaults initialize parameters except in deliberately saturated mutants. The local suite uses one forward/backward pass and two no-gradient counterfactual passes. An execution is flagged if any applicable contract fails; a configuration is faulty if at least half its stress executions are flagged. In the reported matrix, every mutant execution is flagged and every valid-control execution passes. Repeated executions are not independent defect cases.

\section{Study Design}
\subsection{Controlled benchmark and metrics}
Six valid spatial families---sigmoid channel, sigmoid spatial, channel softmax, spatial softmax, CBAM-like channel--spatial, and residual sigmoid---are instantiated at widths $C\in\{4,8,16\}$. Eleven mutations cover singleton-channel and singleton-spatial softmax, detachment, ignored attention, zero residual mixture, batch-axis softmax, first-sample broadcast, positive/negative saturation, nonfinite arithmetic, and incompatible shape: 33 mutants and 18 controls.

Five sequence families---token sigmoid, feature sigmoid, feature softmax, residual token, and recurrent-update gates---use $D\in\{4,8,16\}$. Ten mutations cover singleton-feature softmax and the shared graph, batch, saturation, numerical, and shape faults: 30 mutants and 15 controls.

Each configuration receives seeds $\{17,43,101,2027,4099\}$, three sizes, batches $\{2,4,7\}$, and Gaussian, uniform, ReLU-sparse, and positive-skew inputs: 180 executions per configuration and 17,280 overall. The final run used a fixed matrix and thresholds, with float32 PyTorch 2.9.1+cpu. Configuration-level mutant recall and control specificity receive two-sided 95\% Clopper--Pearson intervals. Ablations, thresholds, timing, and public-patch results are analyzed separately; intervals describe finite-set discrimination, not prevalence.

\subsection{Public patches and retrospective verification}
A GitHub commit search on 13 September 2026 covered Transformers, Diffusers, pytorch-image-models, and MONAI. Eligibility required an immutable patch, developer description or regression test, mapping to a declared contract, and a CPU-executable reduction without weights or proprietary data. Five pairs qualified (Table~\ref{tab:patches}); an XGLM fp16 patch was excluded as a duplicate of the OPT mechanism.

\begin{table}[t]
\centering
\caption{Frozen public-patch pilot. Contracts were selected before replay outcomes; commit prefixes identify archived full hashes.}
\label{tab:patches}
\small
\begin{tabular}{p{0.32\linewidth}p{0.32\linewidth}p{0.26\linewidth}}
\toprule
Project / PR / commit & Developer-described defect & Contract\\
\midrule
Transformers \#47946 \texttt{e0aeab4c9f71} & Encoder mask discarded & Protected-input invariance\\
Transformers \#44397 \texttt{8757098be4d2} & Attention scaling ignored & Option influence\\
Diffusers \#9517 \texttt{acd6d2c42f0f} & Attention kwargs not forwarded & Argument influence\\
Transformers \#17437 \texttt{d444edb3f63d} & fp16 masked-softmax NaNs & Finiteness\\
Transformers \#48679 \texttt{5bed62964cfe} & First-step conditioning dropped & Conditioning preservation\\
\bottomrule
\end{tabular}
\end{table}

The commits provide developer evidence~\cite{hf_gpt2mask,hf_gpt2scale,hf_flux,hf_opt,hf_musicgen}. Each experiment is a minimal semantic replay, not a full historical checkout. Buggy/fixed forms share generated inputs and five seeds where relevant. Detection requires every buggy execution to fail and every fixed execution to pass.

A separate frozen pool contains 35 landed changes, five per project across seven projects, with an 18 September 2026 cutoff. Two external engineers received identical public links, label guidance, and a machine-assisted preliminary coding draft. Both attested independence from GateCheck design and implementation, absence of execution-outcome access, and consent to de-identified research use. They checked and could overwrite draft labels. This is retrospective verification, not independent annotation from scratch or a practitioner study. Unanimous inclusion requires two ``Yes'' labels; verified but unexecuted candidates are not detections. Review time was not analyzed because per-case minute fields were blank.

\subsection{Framework parity}
Five matched definitions in PyTorch 2.9.1+cpu and JAX 0.11.1~\cite{paszke2019pytorch,jax2018} comprise a valid sigmoid gate and singleton-softmax, ignored-path, batch-softmax, and positive-saturation faults. Five seeds yield 50 executions. We compare pass/fail decisions, not tensor equality.

\section{Controlled Results}
\subsection{RQ1: detection and specificity}
All 63 mutants are detected and all 33 controls pass: recall 1.00 (95\% CI 0.943--1.00), specificity 1.00 (0.894--1.00). Spatial results are 33/33 mutants and 18/18 controls; sequence results are 30/30 and 15/15. Execution repetitions do not increase the independent case count.

\begin{figure}[t]
\centering
\includegraphics[width=\linewidth]{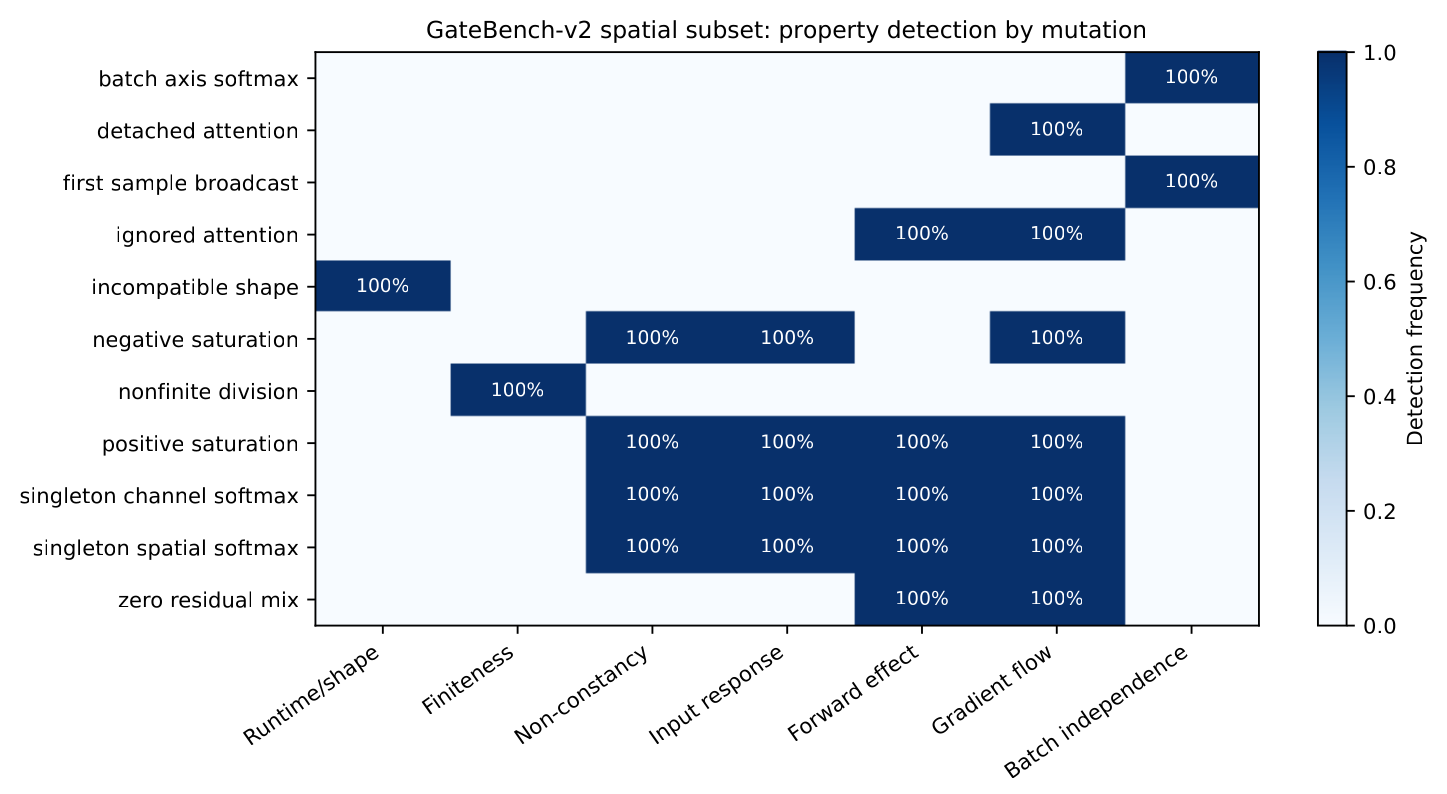}
\caption{Spatial mutation/probe activation over 540 executions per mutation (three widths, five seeds, three sizes, three batches, four distributions). Blank cells are zero.}
\label{fig:heatmap}
\end{figure}

Figure~\ref{fig:heatmap} shows complementary signatures. Detachment retains forward response but fails gradient connectivity. Ignored attention and zero mixture fail forward effect and gradients. Batch-axis softmax and first-sample broadcast pass per-sample value and gradient probes; only the batch counterfactual exposes their coupling. Singleton softmax and positive saturation fail dynamics, forward effect, and gradients. Negative saturation changes the output toward zero while remaining input-insensitive and gradient-isolated.

\subsection{RQ2: ablation, thresholds, and cost}
\begin{figure}[t]
\centering
\includegraphics[width=\linewidth]{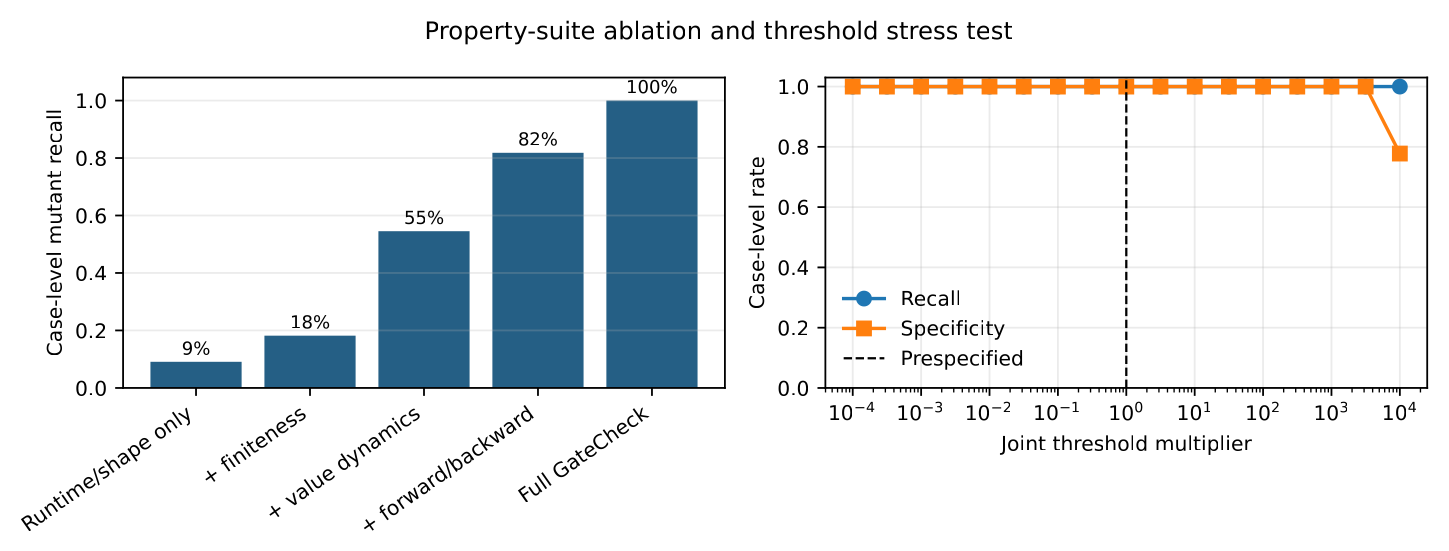}
\caption{Spatial-partition cumulative ablation and joint threshold multiplier sweep. Perfect separation persists through $3{,}162\times$; at $10^4$, four valid spatial controls are falsely flagged.}
\label{fig:ablation}
\end{figure}

Runtime/shape checks detect 6/63 mutants (9.5\%). Adding finiteness reaches 12/63 (19.0\%); value dynamics reaches 33/63 (52.4\%); forward/backward checks reach 51/63 (81.0\%); batch independence completes 63/63. All variants retain 33/33 specificity. Figure~\ref{fig:ablation} plots spatial-partition ablations; the combined counts above are archived separately.

Spatial leave-one-probe-out recall falls to 90.9\% without runtime/shape, finiteness, or gradient connectivity, and to 81.8\% without batch independence. Omitting non-constancy, input response, or forward effect alone leaves 100\% recall because other probes cover those mutants. The threshold sweep preserves separation from $10^{-4}$ through 3,162 times defaults; at $10^4$, spatial specificity is .778. This plateau does not calibrate other architectures or precisions. Median CPU probe time, including construction and backward probing, is 2.20\,ms spatially (95th percentile 6.94\,ms) and 0.72\,ms for sequences (1.35\,ms); these are host-specific descriptions.

\section{RQ3: Public Patches and Framework Parity}
Table~\ref{tab:agree} reports retrospective agreement. Nine candidates from five projects receive unanimous inclusion; all five executed replays belong to that set. Four additional unanimous candidates remain unexecuted, and four inclusion disagreements remain unresolved. Imbalanced labels help explain low defect-status $\alpha$ despite high raw agreement.

\begin{table}[t]
\centering
\caption{Agreement between two retrospective reviewers on 35 public changes.}
\label{tab:agree}
\begin{tabular}{lcc}
\toprule
Field & Agreement & Nominal $\alpha$\\
\midrule
Defect status & 32/35 (91.4\%) & .363\\
Primary contract & 30/35 (85.7\%) & .829\\
Corpus inclusion & 31/35 (88.6\%) & .739\\
Relation support & 19/35 (54.3\%) & .341\\
\bottomrule
\end{tabular}
\end{table}

Every buggy replay violates its selected contract and every fixed replay passes. Both case-level recall and specificity are 1.00, with exact intervals 0.478--1.00. Runtime/shape checks detect 0/5; finiteness detects only the OPT fp16 fault (1/5). The remaining cases require influence, preservation, or invariance. For GPT-2, replacing masked encoder states with $10^6$ changes buggy output by median relative $L_2$ distance $1.36\times10^6$; the fixed output is invariant. Scaling and processor-argument bugs show zero option response before repair and nonzero response afterward. MusicGen drops conditioning with an empty pre-created cache; the fixed guard preserves it at step zero. Five selected reductions cannot establish broad field reliability.

PyTorch and JAX agree on all 25 case--seed decisions, detecting four fault definitions and passing the valid control. This does not establish accelerator, compiler, or TensorFlow coverage.

\section{RQ4: Brain-Tumor Case Study}
\subsection{Patient-grouped protocol}
The public Cheng contrast-enhanced T1 dataset contains 3,064 slices from 233 patients~\cite{cheng2015enhanced,cheng2017dataset}. Tumor-stratified patient partitions precede preprocessing: 163 training patients/2,082 slices, 35 validation/443, and 35 test/539. Test data do not guide checkpoint selection or design.

A compact three-level 2D U-Net~\cite{ronneberger2015unet} uses widths 4, 8, 16, and bottleneck 32. Robust-percentile-normalized inputs are resized to $96\times96$; masks use nearest-neighbor interpolation. Plain U-Net, sigmoid-channel repair, and residual channel--spatial repair share 18-epoch BCE-plus-soft-Dice training, AdamW, and seeds 17, 43, and 101. Tests include clean images, Gaussian noise ($\sigma=.08$), and diagonal multiplicative bias (.65--1.35), which are generic stresses rather than scanner-physics models.

Slices are averaged within patient and then across seeds. Uncertainty uses 5,000 patient-bootstrap samples~\cite{efron1994bootstrap}; paired Wilcoxon tests~\cite{wilcoxon1945} and Holm correction~\cite{holm1979} cover six repair/condition comparisons. This aligns evaluation with the independent unit~\cite{maierhein2024metrics,mongan2020claim}.

\subsection{Mechanism and task performance}
\begin{figure}[t]
\centering
\includegraphics[width=\linewidth]{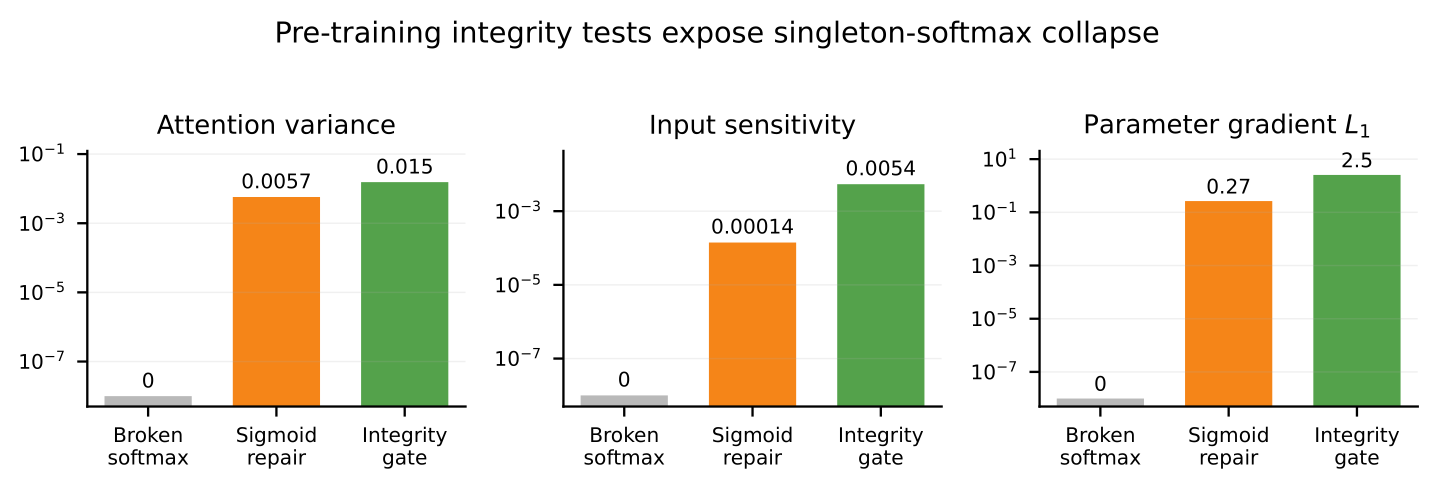}
\caption{Fixed-input integrity audit. Zeros are plotted at $10^{-8}$ for log-axis visibility. Gradient magnitudes indicate connectivity, not superiority across parameterizations.}
\label{fig:audit}
\end{figure}

The singleton-softmax gate produces an all-one attention map, zero attention variation/input response, identity forward output, and zero score-parameter gradients. Copying shared U-Net weights into plain and broken-gate networks gives bitwise-identical logits on a fixed input. Repairs restore activity, as Fig.~\ref{fig:audit} shows, but do not establish a clinical-performance improvement.

\begin{table}[t]
\centering
\caption{Patient-level Dice averaged over three seeds ($n=35$). Parentheses give clean-condition 95\% patient-bootstrap intervals.}
\label{tab:dice}
\begin{tabular}{lccc}
\toprule
Model & Clean & Noise & Bias field\\
\midrule
Plain U-Net & .559 (.480--.632) & .522 & .534\\
Sigmoid repair & .572 (.493--.650) & .538 & .546\\
Integrity gate & .569 (.488--.641) & .536 & .548\\
\bottomrule
\end{tabular}
\end{table}

Neither clean comparison survives correction: sigmoid raw $p=.238$, Holm $p=.477$; integrity raw $p=.081$, Holm $p=.324$. Integrity gains .0140 under noise (raw $p=.0287$, Holm $p=.1436$) and .0142 under bias (raw $p=.0137$, Holm $p=.0821$). No planned comparison survives Holm correction.

Incorrectly treating 539 slices as independent changes inferential strength. For the sigmoid repair under noise, patient-level $\Delta=.0165$ gives raw $p=.115$, Holm $p=.344$; slice pseudoreplication gives $\Delta=.0147$, raw $p=.0011$, Holm $p=.0067$. This is a methodological sensitivity analysis, not evidence for a significant repair effect. Software integrity and valid statistical units are separate requirements.

\section{Discussion and Limitations}
Passing GateCheck establishes activity of declared relations, not complete correctness, usefulness, or safety. Value probes expose degeneracy, forward and backward probes expose no-ops and graph disconnection, and counterfactuals test isolation and declared interfaces. Developers must specify applicable relations and retain fixed implementations as regression controls; documented options can legitimately coincide on unsuitable probe inputs.

\paragraph{Construct and internal validity.} Controlled mutations and small canonical controls are author-designed, and probe/mutant co-development creates benchmark bias. Public-patch contracts were selected from developer evidence before replay outcomes, but the same researcher selected and reduced the cases. Both external reviewers began from one preliminary draft; relation-support agreement is only 19/35. Frozen protocols, immutable hashes, fixed controls, threshold sweeps, and retained disagreements reduce these threats without eliminating them.

\paragraph{External validity.} Five reduced pairs from two Hugging Face repositories are a convenience pilot, not a representative real-fault corpus. Full historical stacks, stochastic gates, mixture-of-experts routing, quantization, distributed training, and accelerators remain untested. Extra executions of existing configurations cannot replace new independent faults, blinded annotation from scratch, and measurement of false alarms and specification effort in developer workflows.

\paragraph{Case-study validity.} One historical two-center dataset, 35 held-out patients, resized 2D inputs, a roughly 31k-parameter model, and three seeds cannot establish state-of-the-art clinical performance. There is no external cohort, 3D context, scanner subgroup analysis, or tuned nnU-Net comparison~\cite{isensee2021nnunet}; corruptions are synthetic. The evidence concerns mechanistic integrity and correct evaluation practice.

\section{Reproducibility, Ethics, and Disclosure}
The anonymous replication package contains source, seven automated tests, frozen protocols, versions, all 17,380 controlled/patch/parity execution rows, aggregates, reviewer labels, agreement analysis, and figures. From its root, \texttt{bash a\_star\_research/run\_all.sh} reruns tests and analyses. The script in \texttt{a\_star\_research/annotations} reproduces reviewer agreement and inclusion decisions. Raw MRI data remain at the cited CC BY 4.0 figshare release.

Two adult engineers voluntarily verified public changes and consented to use of de-identified labels. The artifact excludes identifying metadata, contacts, consent records, and private mappings; experience is coarsely reported and review time is not analyzed. The exercise evaluates public patches and is not a practitioner study. Generative AI assisted with drafting and editing the manuscript. Reported numbers derive from executed programs and archived outputs. The author remains responsible for the method, code, citations, and claims.

\section{Conclusion}
GateCheck makes component dynamics, forward/backward connectivity, batch isolation, and declared influence/invariance executable before training. It separates all controlled mutants and controls, transfers to matched PyTorch/JAX definitions, and exposes five patch-derived mechanisms within explicit small-sample limits. The singleton-softmax case distinguishes an active mechanism from improved task performance. Passing contracts supports software-integrity claims without guaranteeing model quality or universal detection.

\end{document}